# Strong anharmonic effects of four-phonon scattering on thermal conductivity of 3R-$MoS_2$

Guoxiang Deng[1], Guangzhao Qin[2,3], Han Xie[1,4,a)]

[1] School of Energy and Materials, Shanghai Polytechnic University, Shanghai 201209, China

[2] State Key Laboratory of Advanced Design and Manufacturing Technology for Vehicle, College of Mechanical and Vehicle Engineering, Hunan University, Changsha 410082, China

[3] School of Physics, Zhengzhou University, Zhengzhou 450001, China

[4] School of Integrated Circuits, Shanghai Polytechnic University, Shanghai 201209, China

[a)] Corresponding author: Han Xie (xiehan@sspu.edu.cn)

## Abstract

3R-$MoS_2$ has attracted considerable attention as a promising layered semiconductor for electronic and optoelectronic applications. However, the influence of four-phonon scattering on its thermal conductivity remains unclear. In this letter, we use first-principles calculations to investigate lattice thermal transport in bulk 3R-$MoS_2$. With both three- and four-phonon scattering included, the in-plane and cross-plane thermal conductivities at 300 K are 52.18 and 1.79 W $m^{-1}$ $K^{-1}$, respectively. In the three-phonon calculation, phonons below about 2 THz account for 86.7% of the cross-plane thermal conductivity but only 37.5% of the in-plane thermal conductivity. Four-phonon scattering reduces their contribution by more than 95% in both directions. The ratio of in-plane to cross-plane thermal conductivity thus increases from 11.95 for three-phonon scattering alone to 29.21. Our work may help to elucidate the thermal transport mechanism in 3R-$MoS_2$.

## Main Text

Molybdenum disulfide ($MoS_2$), a typical layered transition-metal dichalcogenide, is regarded as a promising channel material for future field-effect transistors.[1,2] In recent years, interfacial epitaxy has enabled the preparation of large-area single crystals of 3R-$MoS_2$.[3] Owing to its distinctive electronic and optical properties,[4] 3R-$MoS_2$ shows promise for use in micro- and nanoscale electronic and optoelectronic devices.[5,6] However, as device dimensions shrink and integration densities increase, the temperature rise caused by localized heat accumulation can limit device performance.[7,8] An accurate evaluation of the thermal conductivity of 3R-$MoS_2$ can therefore provide a basis for the thermal design of these devices.[9]

The thermal conductivity of $MoS_2$ has been studied both experimentally and theoretically. Researchers have measured the in-plane thermal conductivity of monolayer and few-layer $MoS_2$ using Raman thermometry.[10–12] First-principles calculations have examined phonon linewidths in a single layer[13] and the effect of interlayer coupling on phonon dispersion.[14,15] Gu et al.[16] found that the in-plane thermal conductivity decreases toward the bulk value as the number of layers increases. They attributed this trend to changes in phonon dispersion and anharmonic interactions. Stacking also affects the vibrational properties of $MoS_2$.[17,18] Yang et al.[19] linked thermal switching to the combined effects of the 2H–3R phase transition and polarization reorientation.

Advances in phonon transport calculations have made it possible to quantify the effect of four-phonon scattering on thermal conductivity.[20–22] Chaudhuri et al.[23] found that calculations neglecting four-phonon scattering substantially overestimate the thermal conductivity of monolayer $MoS_2$ at 300 K. Interlayer coupling modifies phonon dispersion[14,24] and scattering,[16] so this result cannot be directly extended to bulk $MoS_2$. Previous studies have examined how four-phonon scattering affects its cross-plane thermal conductivity.[25,26] The change in anisotropy, however, depends on the fractional reductions in both directions.[27] For bulk 3R-$MoS_2$, it remains unclear how strongly four-phonon scattering alters the ratio of in-plane to cross-plane thermal conductivity and which phonons govern this change.

In this letter, we combine first-principles calculations with the phonon Boltzmann transport equation (BTE) to study anisotropic lattice thermal transport in bulk 3R-$MoS_2$. We compare the in-plane and cross-plane thermal conductivities calculated with three-phonon scattering alone and with both three- and four-phonon scattering. To identify the phonons that carry heat in each direction, we evaluate the contributions of different phonon branches and frequency ranges to the in-plane and cross-plane thermal conductivities and compare the corresponding group velocity components. We then examine the frequency dependence of the scattering rates and the relative contributions of the four-phonon scattering channels. Finally, we analyze the cumulative thermal conductivity as a function of phonon mean free path.

First-principles calculations are performed within density functional theory using VASP.[28] The electron–ion and exchange–correlation interactions are described by the projector augmented-wave method[29,30] and the Perdew–Burke–Ernzerhof functional,[31] respectively. Interlayer van der Waals interactions are accounted for using the DFT-D3 method with Becke–Johnson damping.[32,33] The plane-wave cutoff energy is 600 eV, and a Gaussian smearing of 0.05 eV is used for the electronic occupations. Structural optimization employs a $\Gamma$-centered $9 \times 9 \times 3$ $k$-point mesh, with electronic energy and force convergence thresholds of $10^{-7}$ eV and 0.006 eV $Å^{-1}$, respectively. Second-, third-, and fourth-order interatomic force constants are obtained by finite displacements in a $3 \times 3 \times 1$ supercell containing 81 atoms, with a displacement increment of 0.01 Å. The atomic forces for the displaced configurations are calculated using a $\Gamma$-centered $3 \times 3 \times 2$ $k$-point mesh and an electronic convergence threshold of $10^{-8}$ eV. The phonon dispersion is calculated using Phonopy.[34]

The thermal conductivity is obtained by solving the linearized BTE using ShengBTE and its FourPhonon extension.[35,36] The three-phonon calculation (3ph) employs a $47 \times 47 \times 9$ $q$-point mesh, and the calculation including both three- and four-phonon scattering (3ph+4ph) employs a $15 \times 15 \times 4$ mesh. Three-phonon scattering is treated iteratively in both calculations,[37] with isotope scattering included[38] and boundary scattering neglected. Four-phonon scattering rates are evaluated by random sampling of 20 million candidate processes per initial mode and scattering channel[39] and included only in the diagonal elements of the collision operator.[36] The scattering rates are averaged over each frequency interval using the multiplicities of the irreducible wave vectors as weights.

The thermal conductivity tensor is given by[35]

$$\kappa_{\alpha\beta} = \frac{1}{N_q V} \sum_{\lambda} C_{\lambda} v_{\lambda,\alpha} F_{\lambda,\beta}, \tag{1}$$

where $\lambda = (\boldsymbol{q}, s)$ denotes a phonon mode of wave vector $\boldsymbol{q}$ and branch $s$, $N_\mathrm{q}$ is the number of wave vectors, and $V$ is the unit cell volume. Here $C_\lambda$ is the mode heat capacity, $v_{\lambda,\alpha}$ is the $\alpha$ component of the group velocity, and $F_{\lambda,\beta}$ is the $\beta$ component of the vector solution of the linearized transport equation. With the $z$ axis parallel to the $c$ axis, the in-plane and cross-plane thermal conductivities are defined as

$$\kappa_{\parallel} = \frac{\kappa_{xx}+\kappa_{yy}}{2}, \quad \kappa_{\perp} = \kappa_{zz}. \tag{2}$$

The relative reduction in thermal conductivity along direction $d$ is defined as

$$\eta_d = \frac{\kappa_d^{(3)}-\kappa_d^{(3+4)}}{\kappa_d^{(3)}} \times 100\%, \tag{3}$$

where $\kappa_d^{(3)}$ and $\kappa_d^{(3+4)}$ denote the 3ph and 3ph+4ph thermal conductivities, respectively, for $d = \parallel$ or $\perp$. We obtain the thermal conductivity of a given branch or frequency interval by summing the corresponding mode contributions in Eq. (1). For each frequency interval, we calculate the root-mean-square group velocity in each direction using the mode heat capacities as weights. We sum the terms in Eq. (1) below a given frequency to obtain the cumulative thermal conductivity in each direction. Dividing the difference between the two cumulative thermal conductivities by the total decrease gives the fraction of that decrease attributable to phonons below the chosen frequency. Normalizing the same difference by the total three-phonon thermal conductivity gives its contribution to the fractional reduction in Eq. (3). The two calculations use different $q$-point meshes, which may affect the calculated reductions.[40]

As shown in Fig. 1, the nine-atom hexagonal unit cell of bulk 3R-$MoS_2$ contains three Mo and six S atoms. Adjacent S–Mo–S layers are laterally displaced, forming a three-layer stacking sequence along the $c$ axis.[5] The lattice constants used in the phonon calculations are $a = b =$ 3.1522 Å and $c =$ 17.9867 Å.

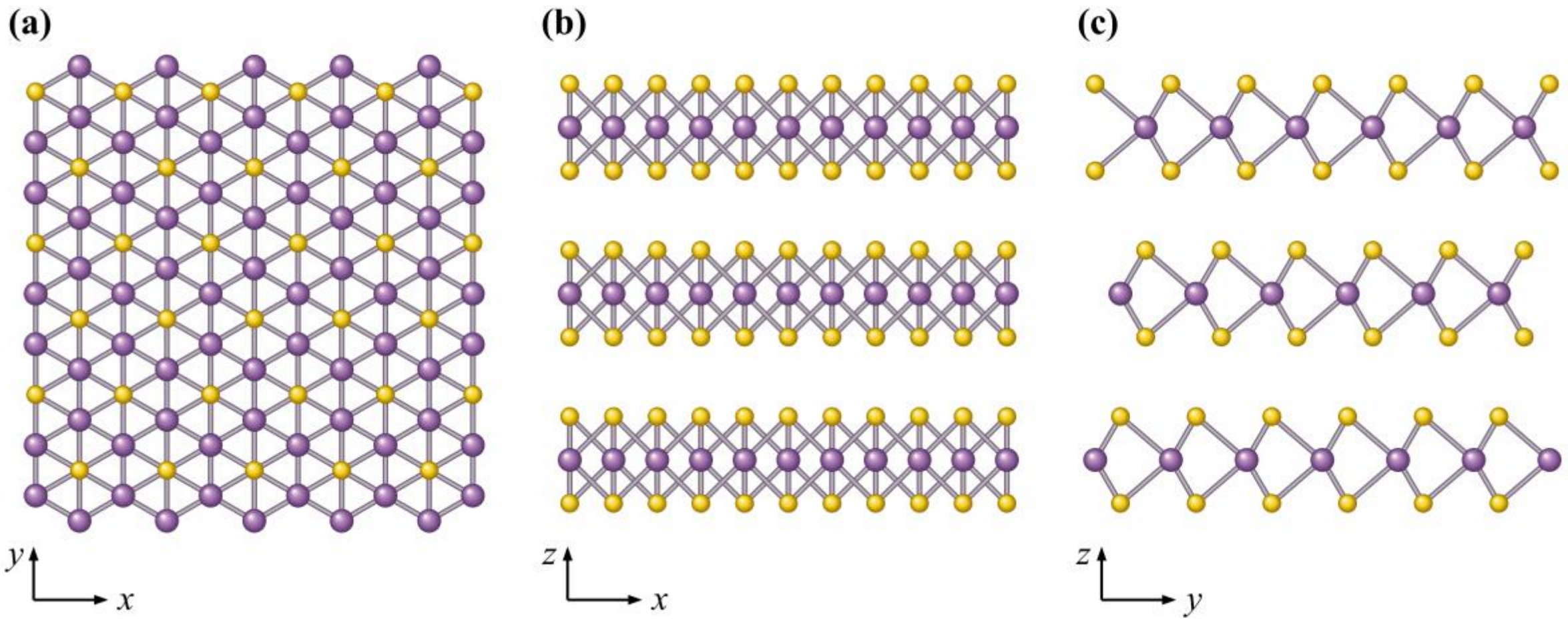

**FIG. 1.** Bulk 3R-$MoS_2$ projected onto the (a) $xy$, (b) $xz$, and (c) $yz$ planes. Purple and yellow spheres denote Mo and S atoms, respectively.

Figure 2(a) shows the phonon dispersion of bulk 3R-$MoS_2$ along the Γ–M–K–Γ–A–L–H–A path. No appreciable imaginary frequencies are observed along this path. Several phonon branches exhibit much weaker dispersion along the cross-plane Γ–A direction than along the in-plane Γ–M direction. Since the slope of a phonon branch is proportional to the group velocity component along the path, the flatter branches along Γ–A indicate smaller cross-plane group velocity components. This contrast suggests that a broader range of frequencies contributes to in-plane thermal transport. Figure 2(b) shows the three acoustic branches along Γ–M. Near Γ, the longitudinal acoustic (LA) branch has the steepest slope, followed by the transverse acoustic (TA) and out-of-plane acoustic (ZA) branches. In the nine-atom hexagonal cell of Fig. 1, zone folding brings additional branches into the frequency range of the acoustic modes. Summing over the three acoustic branches alone would therefore omit part of the low-frequency contribution to thermal conductivity.

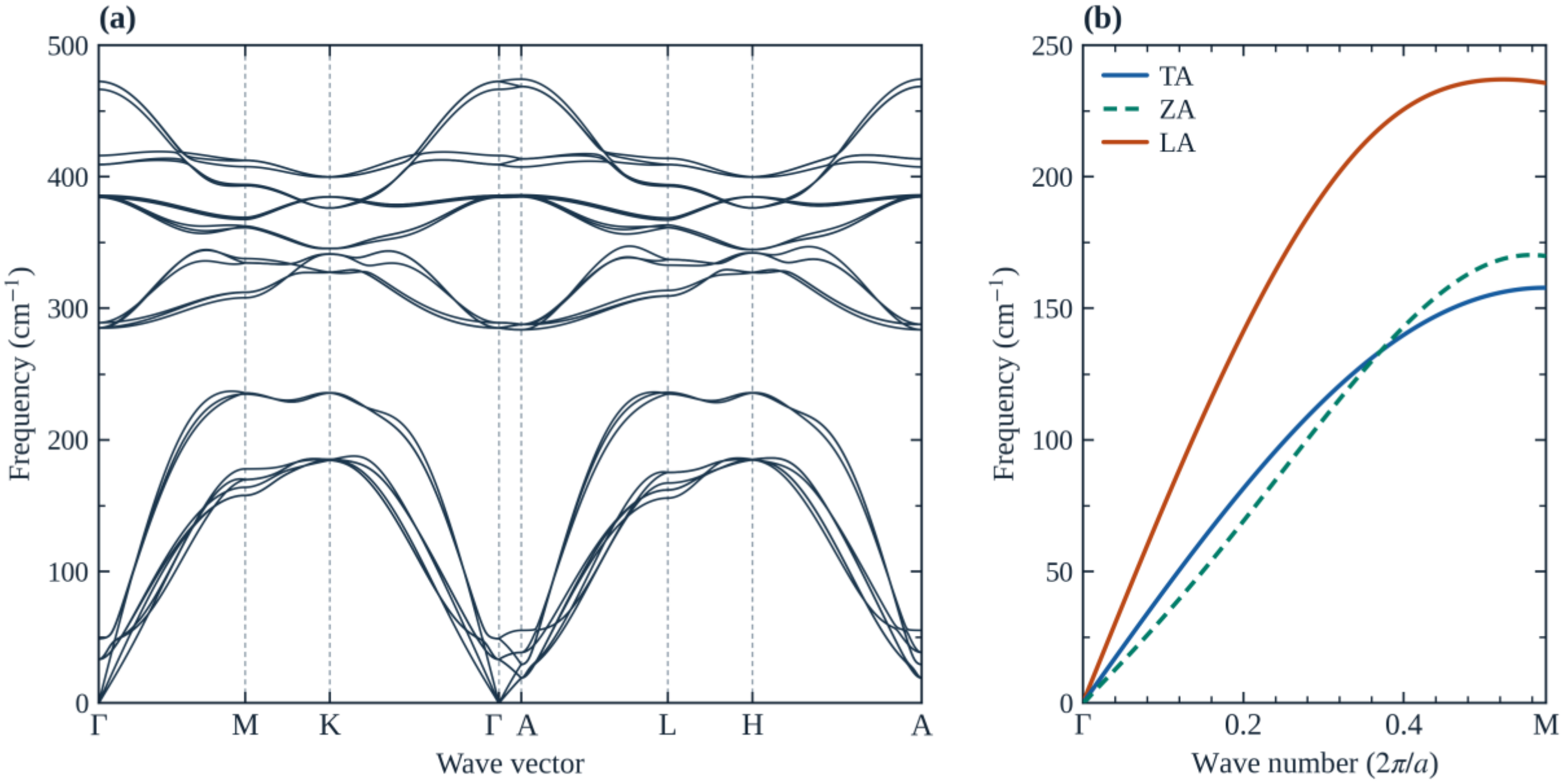

**FIG. 2.** (a) Phonon dispersion of bulk 3R-$MoS_2$ along the high-symmetry path Γ–M–K–Γ–A–L–H–A. (b) Longitudinal acoustic (LA), transverse acoustic (TA), and out-of-plane acoustic (ZA) branches along Γ–M.

At 300 K, the in-plane and cross-plane thermal conductivities of bulk 3R-$MoS_2$ calculated with three-phonon scattering are 254.53 and 21.29 W $m^{-1}$ $K^{-1}$, respectively [Figs. 3(a) and 3(b)]. When four-phonon scattering is included, the corresponding values decrease to 52.18 and 1.79 W $m^{-1}$ $K^{-1}$. Although the absolute decrease is greater in the in-plane direction, the relative decrease is larger across the layers (91.6%) than along them (79.5%). It is also observed that the anisotropy ratio $\kappa_{\parallel}/\kappa_{\perp}$ more than doubles, increasing from 11.95 to 29.21. Our three-phonon results exceed the room-temperature in-plane and cross-plane thermal conductivities of 98 and 3.5 W $m^{-1}$ $K^{-1}$ reported by Gu et al.[16] for bulk $MoS_2$ in the absence of boundary scattering. This discrepancy is mainly attributed to the different material structures used in the two calculations. For monolayer $MoS_2$, Chaudhuri et al.[23] found that four-phonon scattering reduces the thermal conductivity from 133.5 to 27.7 W $m^{-1}$ $K^{-1}$ at 300 K. The resulting reduction of 79.3% is close to the in-plane reduction of 79.5% obtained here for bulk 3R-$MoS_2$ but smaller than the cross-plane reduction of 91.6%.

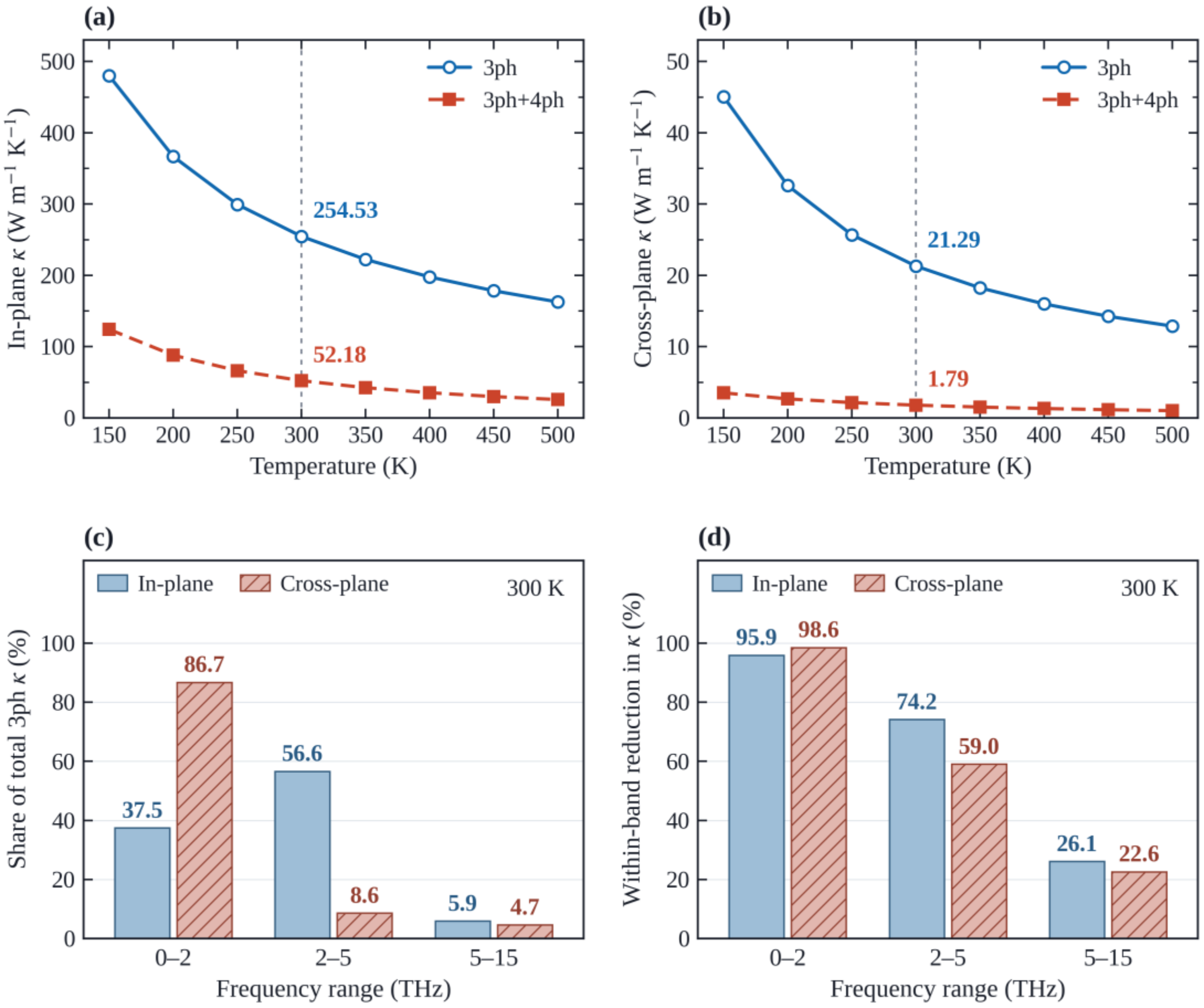

**FIG. 3.** (a) In-plane and (b) cross-plane thermal conductivities of bulk 3R-$MoS_2$ for 3ph (circles) and 3ph+4ph (squares). Vertical dashed lines mark 300 K. (c) Percentage contributions of different frequency ranges to the total 3ph thermal conductivity in each direction at 300 K. (d) Relative reduction in thermal conductivity within each frequency range upon inclusion of four-phonon scattering at 300 K. The frequency boundaries in (c) and (d) are approximate.

To understand why the fractional reduction is larger across the layers, we first examine how much heat each phonon branch carries in the three-phonon calculation. We track the acoustic branches radially from $\Gamma$ using the overlap of phonon eigenvectors at successive wave vectors. Among the three acoustic branches, the LA branch makes the largest contribution to thermal conductivity in both directions, accounting for 25.12% and 32.21% of the in-plane and cross-plane thermal conductivities, respectively. TA and ZA branches contribute 15.73% and 7.58% to the in-plane thermal conductivity and 8.73% and 16.82% to the cross-plane thermal conductivity, respectively. The remaining branches, including the folded modes in Fig. 2, together account for 51.57% of $\kappa_{\parallel}$ and 42.23% of $\kappa_{\perp}$. Several of these branches overlap in frequency with the acoustic branches, so their contributions must also be included when assessing the role of low-frequency phonons.

The difference between heat transport along and across the layers is evident even within a single branch. For the LA branch, phonons below approximately 2 THz account for 98.8% of its cross-plane thermal conductivity but only 60.9% of its in-plane thermal conductivity. For each of the two transverse acoustic branches, the fraction carried by these low-frequency phonons is also larger across the layers than along them. Figure 3(c) shows the contributions of all branches grouped by frequency. In the three-phonon calculation, phonons below about 2 THz contribute 86.7% of the cross-plane thermal conductivity and only 37.5% of the in-plane thermal conductivity. In contrast, phonons between 2 and 5 THz account for 56.6% of the in-plane thermal conductivity but only 8.6% of the cross-plane thermal conductivity.

In layered materials, differences in phonon group velocities along and across the layers contribute to thermal conductivity anisotropy.[41] The scattering rate of a given phonon mode is independent of the direction of heat flow. As Eq. (1) shows, however, the contribution of that mode to the thermal conductivity depends on the components of the group velocity and the BTE solution along that direction.[42] To quantify the contrast in Fig. 2(a), we compare the heat-capacity-weighted root-mean-square group velocities on the three-phonon mesh at 300 K.[25] Along the $c$ axis, the root-mean-square velocity below 2 THz is about 2.5 times that at 2–5 THz. The corresponding in-plane values are nearly equal. This difference helps explain why phonons at 2–5 THz contribute appreciably to in-plane transport but carry relatively little heat across the layers.

As shown in Fig. 3(d), four-phonon scattering reduces the contribution of phonons below about 2 THz by 95.9% in plane and 98.6% across the layers. The two reductions are similar within this frequency range, but these phonons initially carry a much larger fraction of the heat across the layers [Fig. 3(c)]. The loss in this range therefore amounts to 85.5% of the original cross-plane thermal conductivity but only 35.9% of the original in-plane thermal conductivity. The low-frequency contribution alone thus accounts for 93.3% of the total decrease in $\kappa_{\perp}$ and 45.2% of that in $\kappa_{\parallel}$. Earlier work on bulk $MoS_2$ likewise identified low-frequency phonons as the main contributors to the cross-plane reduction.[25] In bulk 3R-$MoS_2$, the largest contribution to the in-plane decrease comes from phonons at 2–5 THz. Together, the two frequency intervals account for more than 97% of the decrease in each direction. In both frequency intervals above about 2 THz, the fractional reduction is larger along the layers than across them [Fig. 3(d)]. These phonons, however, initially carry only a small fraction of the heat across the layers. The greater weight of low-frequency phonons in cross-plane transport explains the larger fractional decrease in cross-plane thermal conductivity and the resulting increase in $\kappa_{\parallel}/\kappa_{\perp}$.

Figures 4(a) and 4(b) show that four-phonon scattering competes most strongly with three-phonon scattering at low frequencies. At 300 K, the mean three- and four-phonon scattering rates are comparable at 4–5 THz. At 1–3 THz, the mean four-phonon scattering rate is about six times the mean three-phonon scattering rate. The ratio is even larger below 1 THz. Redistribution processes, in which two phonons scatter into two others,[20,36] account for 83.4% of the mean four-phonon scattering rate at 1–3 THz.

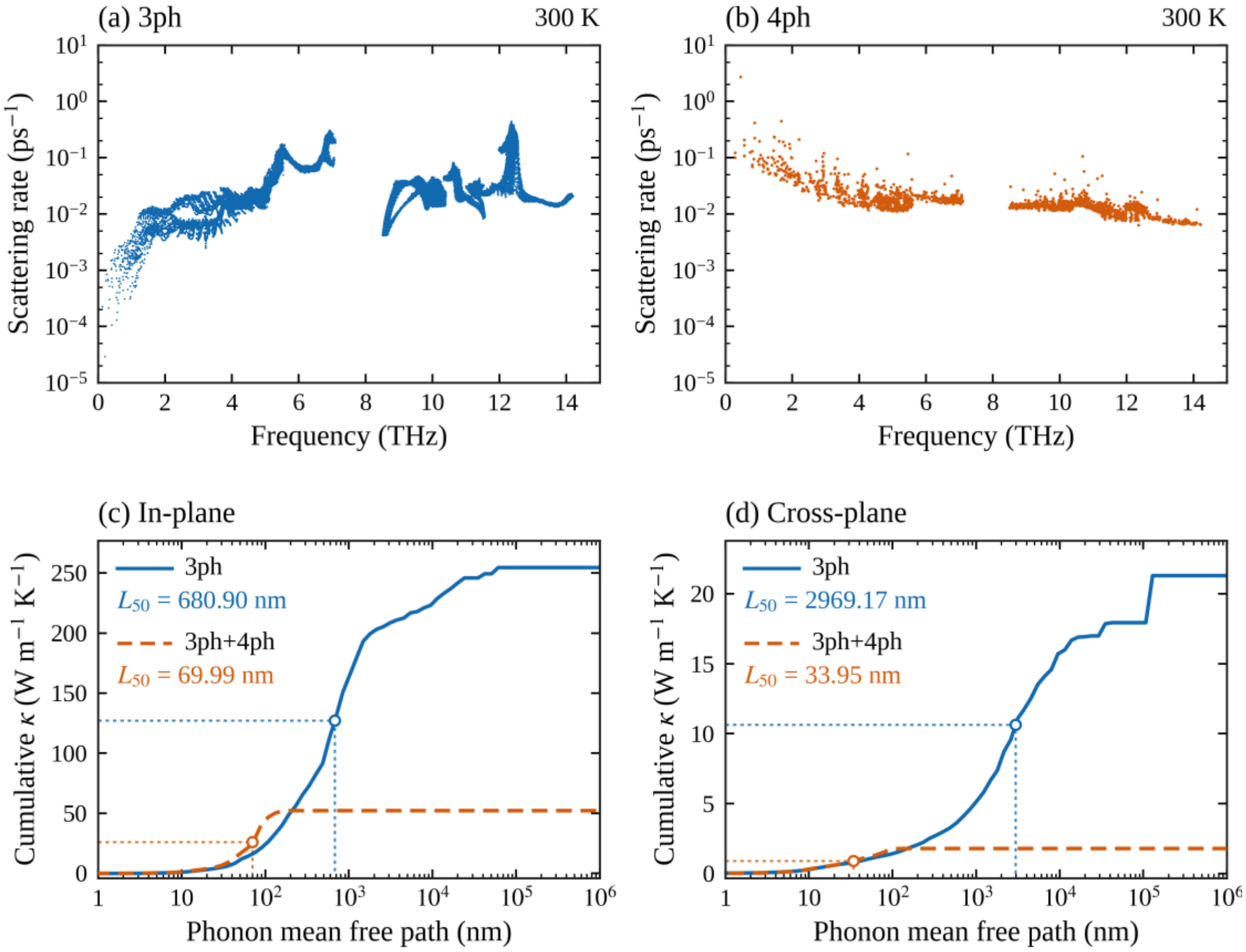

**FIG. 4.** Phonon transport in bulk 3R-$MoS_2$ at 300 K. (a) Three-phonon and (b) four-phonon scattering rates on the $47 \times 47 \times 9$ and $15 \times 15 \times 4$ meshes, respectively, excluding $\Gamma$. Cumulative (c) in-plane and (d) cross-plane thermal conductivities as functions of phonon mean free path. Open circles mark $L_{50}$ for the 3ph (solid) and 3ph+4ph (dashed) curves.

The directional contrast is especially pronounced among low-frequency phonons with long mean free paths (MFPs). A mode-resolved analysis of the three-phonon results at 300 K shows that phonons below about 2 THz with MFPs exceeding 1 μm contribute about three-quarters of $\kappa_{\perp}$ but less than one-third of $\kappa_{\parallel}$. Figures 4(c) and 4(d) show the cumulative thermal conductivity as a function of MFP for all phonon frequencies.[43,44] Within a given calculation, each mode enters both curves at the same MFP.[35] Its weight on each curve equals its contribution to the corresponding thermal conductivity. We denote by $L_{50}$ the MFP at which the cumulative thermal conductivity reaches half the total in the corresponding direction. Including four-phonon scattering reduces $L_{50}$ from 2969 to 34 nm across the layers and from 681 to 70 nm along them. The cross-plane value thus falls below the in-plane value, consistent with the diminished contribution of low-frequency phonons with long MFPs to cross-plane transport.

In summary, we have investigated lattice thermal transport in bulk 3R-$MoS_2$ using first-principles calculations and the phonon BTE. At 300 K, including four-phonon scattering reduces the calculated in-plane and cross-plane thermal conductivities by 79.5% and 91.6%, respectively, increasing the anisotropic ratio from 11.95 to 29.21. Phonons below about 2 THz carry most of the heat across the layers, whereas a broader range of frequencies contributes to in-plane transport. Four-phonon scattering strongly suppresses the low-frequency contribution in both directions, so the cross-plane thermal conductivity undergoes larger fractional reduction. These results are expected to be useful for the thermal design of future 3R-$MoS_2$ devices.

## ACKNOWLEDGMENTS

This work was supported by the National Natural Science Foundation of China (Grant No. 52536004). Computational resources from the National Supercomputer Center in Guangzhou are acknowledged. Han Xie would like to acknowledge Huaqing Xie from Shanghai Polytechnic University for his insightful advice and encouragement.

## AUTHOR DECLARATIONS

### Conflict of Interest

The authors have no conflicts to disclose.

### Author Contributions

**Guoxiang Deng:** Conceptualization (equal); Data curation (lead); Formal analysis (lead); Methodology (equal); Software (lead); Visualization (lead); Writing – original draft (lead). **Guangzhao Qin:** Conceptualization (equal); Resources (equal); Writing – review & editing (equal). **Han Xie:** Conceptualization (equal); Funding acquisition (lead); Methodology (equal); Project Administration (lead); Resources(equal); Writing – review & editing (equal).

## DATA AVAILABILITY

The data that support the findings of this study are available from the corresponding author upon reasonable request.